\documentclass[preprint,onecolumn,nofootinbib]{revtex4}
\pdfoutput=1
\usepackage{float}
\usepackage[colorlinks=true,linkcolor=blue,urlcolor=blue,filecolor=black,citecolor=red,pdfstartview=FitV,pdftitle={},pdfsubject={},pdfkeywords={},pdfpagemode=None,bookmarksopen=true]{hyperref}
\usepackage{graphicx}
\usepackage{amsmath}
\usepackage{mathrsfs}
\usepackage{amsfonts}
\usepackage{amssymb,ulem}
\usepackage{color,xcolor}%
\usepackage{subfigure}
\usepackage{dcolumn}
\usepackage[T1]{fontenc}
\usepackage{array}
\usepackage{booktabs}

\begin{document}

\title{\Large{A glimpse into solid physics via holographic duality}}
\author{Wei-Jia Li}
\thanks{weijiali@dlut.edu.cn}
\affiliation{Institute of Theoretical Physics, School of Physics, Dalian University of Technology,
Dalian 116024, China}

\author{Bu-Fan Shan}
\thanks{shanbufan@mail.dlut.edu.cn}
\affiliation{Institute of Theoretical Physics, School of Physics, Dalian University of Technology,
Dalian 116024, China}

\author{Yuanceng Xu}
\thanks{xuyc@dlut.edu.cn}
\affiliation{Institute of Theoretical Physics, School of Physics, Dalian University of Technology,
Dalian 116024, China}
 
\begin{abstract}
\vspace{1cm}
This paper provides a brief overview of recent progress in applying a simple gravitational
tool known as the holographic axion model to investigate long-distance dynamics of strongly coupled solid systems. We focus on how finite shear deformations reshape the global structure of the dual black hole and how the holographic model describes viscoelastic responses beyond the linear regime, and reveal the interrelations among nonlinear elasticity, thermodynamics,
mechanical failure and quantum complexity. The contents of the paper are mainly based on invited talks
presented at the 2025 Fall Meeting of Chinese Physical Society (CPS) and the 16th Asia Pacific Physics
Conference (APPC16). 
\end{abstract}

\maketitle
\tableofcontents

\section{Introduction}\label{sec:Intro}
The AdS/CFT correspondence (also known as holographic duality) has become a powerful method for studying problems in strongly-coupled phases of quantum matter 
that lie beyond the validity regime of the conventional perturbative framework \cite{Maldacena:1997re,Witten:1998qj,Aharony:1999ti}. By mapping the d-dimensional many-body system in flat space to the d+1-dimensional weakly-coupled gravitational theory in the asymptotic anti-de Sitter spacetime, this duality provides a geometric and perturbative approach for understanding various quantum many-body phenomena with strong interactions, making it a powerful tool not only in high-energy physics, but also in condensed matter and quantum information theory \cite{ammon2015gauge,Hartnoll:2016apf,Hartnoll:2009sz,zaanen2015holographic,CasalderreySolana:2011us,Baggioli:2019rrs,Heller:2016gbp,Florkowski:2017olj}.

Despite its successes in describing the transport properties and collective dynamics of strongly-coupled systems, early holographic studies largely overlooked a key property of real materials---rigidity. Unlike fluids, solid systems resist mechanical deformation through elastic responses, which are correlated with collective excitations such as acoustic phonons that can be understood as the Goldstone bosons from the spontaneous breaking of translational symmetry \cite{Leutwyler:1996er}.  In recent years, substantial progress has been made in building holographic models that can capture the elastic properties of solids and phonon excitations \cite{Amoretti:2016bxs,Alberte:2017cch,Alberte:2017oqx,Amoretti:2017frz,Amoretti:2017axe}. A key strength of the holographic method is that it naturally encodes the finite-temperature dissipation that is intrinsic to real physical systems, through the bulk black hole dynamics. This allows holographic descriptions to bypass the limitations of some conventional methods, for instance, density functional theory (DFT) and zero-temperature effective field theories (EFTs)—approaches applicable mainly for closed systems \cite{PhysRevLett.91.135501,Esposito:2026diu}, which are often difficult to apply when studying transport properties and dissipative phenomena in real materials that are inherently open systems. By unifying elastic responses, phonon dynamics and dissipative effects in a single framework, holography narrows the gap between the theory and the rich physics of real materials.

Furthermore, when a solid is subjected to mechanical loading beyond a critical level, its response crosses over from the reversible elastic deformation to irreversible plastic deformation, a phenomenon known as yielding. With accumulating strain, the material may also undergo shear softening or hardening, reflected in the change of its shear modulus, while part of the mechanical energy is inevitably dissipated into heat, commonly quantified by the viscosity. These nonlinear and dissipative effects are essential to a complete description of their transport properties. Understanding them therefore also calls for a framework, such as holography, that can capture rigidity, nonlinearity and dissipation in a unified way.

Among various holographic constructions of solids, one of the simplest approaches is to couple gravity to a set of massless Stückelberg scalars (also called `axions') \cite{Baggioli:2021xuv}. The  Stückelberg mechanism results in the breaking of diffeomorphism invariance along spatial directions in the bulk, which corresponds to the breaking of the global translations on boundary \cite{Vegh:2013sk}. Over the past decade, the holographic axion model has driven significant progress in unraveling the physics of strongly coupled solids. It has enabled quantitative predictions of non-zero shear modulus as well as phonon dispersion relations \cite{Alberte:2015isw,Alberte:2017oqx}, while shedding light on nonlinear phenomena like shear hardening/softening  or mechanical instability beyond the small shear regime \cite{Baggioli:2020qdg,Baggioli:2023dfj}.  Notably, it has provided insights into amorphous solids by capturing some particular features of disordered systems, from entropy growth to yielding \cite{Pan:2021cux}. More recently, the black hole interior and quantum complexity under finite shear have also been investigated, revealing an unexpected complexity-stress connection \cite{Xu:2025uzo,Xu:2025edz}.

This paper summarizes recent progress on applications of the holographic axion model
to solid systems, with emphasis on understanding their physical properties under finite
shear. The remainder of this paper is organized as follows. In
Sec.~\ref{sec:axions}, we introduce the holographic axion model and the
mechanisms by which translational symmetry is broken.
In Sec.~\ref{sec:finite shear}, we introduce how a finite shear deformation is loaded onto
the dual solid within the holographic setup, and how it generates an anisotropic black hole geometry and
reshapes its interior structure. We then turn to the nonlinear elastic response in
Sec.~\ref{sec:nonlinear}, followed by the thermal entropy in
Sec.~\ref{sec:entropy}. In Sec.~\ref{sec:complexity}, we discuss the complexity of
formation and a universal complexity-stress relation in the large shear limit. In Sec.~\ref{sec:failure}, we address dynamical linear instabilities and mechanical failure of holographic solids. Finally, in sec.~\ref{sec:summary}, we
summarize the main results and outline open questions.

\section{Holographic axion models: roads to broken translations}\label{sec:axions}
Introducing two massless axion fields $\{\phi^I(u,t,x^i),\,I=1,2\}$ in $3+1$-dimensional spacetime, the general bulk action of the holographic axion model can be written as
\begin{align}
&S=\int d^4x\sqrt{-g}\left[{R}-2\Lambda-m^2 W(X,Z)+\dots\right],\\ \nonumber
&\mathcal{I}^{IJ}=\partial_\mu \phi^I\partial^\mu \phi^J,\quad X=\frac{1}{2}\text{Tr}\left[\mathcal{I}^{IJ}\right], \quad Z=\text{Det}\left[\mathcal{I}^{IJ}\right],\quad I,J=1,2, 
\end{align}
where $R$ is the Ricci scalar, $\Lambda$ is the cosmological constant that is taken to be negative, $m^2$ is an effective coupling constant with the dimension of mass squared and $W$ is the general function of $X$ and $Z$. Different choices of $W$ correspond to different boundary systems. One can also add extra terms (e.g., the $U(1)$ gauge field) depending on the specific problems addressed.

Earlier studies of holographic massive gravities show that the spatial translations on the boundary can be effectively broken if one chooses the coordinate-dependent background configuration of the axion fields as follows \cite{Vegh:2013sk}:
\begin{eqnarray}
\bar{\phi}^I=\delta^I_i\,x^i,\quad i=1,2.
\label{axionbg}
\end{eqnarray}
Considering the backreaction, one can obtain AdS black hole solutions that are independent of the $x^i-$ coordinates, significantly simplifying the computations.  From the bulk perspective, the selection (\ref{axionbg}) endows the graviton (spin-2 mode) with a non-zero effective mass, $m_{\text{grav}}=m\,u\,\sqrt{W_X(\bar{X},\bar{Z})}$, through the interaction with the axion fields. Therefore, to avoid tachyonic instability, we require that $W(\bar{X},\bar{Z})\geq 0$ for all cases. For this reason, the holographic axion model above is nothing but a general Lorentz violating massive gravity theory in the Stückelberg formalism \cite{Vegh:2013sk}.

However, the choice (\ref{axionbg}) is not sufficient to ensure that translational symmetry is broken spontaneously in the boundary theory. In fact, some earlier studies constructed holographic models with the canonical kinetic term, $W=X$, to realize momentum relaxation in the dual systems which essentially arises from the explicit breaking of translations \cite{Andrade:2013gsa}. It has been recently recognized that distinct patterns of translational symmetry breaking on the boundary can be realized by adopting different forms for $W$ in the bulk. Specifically, suppose that $W$ decays as $\sim u^A$ near the boundary, with $A$ a constant. Then the asymptotic expansion of the axion fields near the AdS boundary contains two independent branches \cite{Xu:2025edz}:
\begin{eqnarray}
\phi^I(u,t,x^i)\approx\phi^I_{(0)}(t,x^i)+\dots+\phi^I_{(5-A)}(t,x^i)\,u^{5-A}+\dots.
\label{UVexp}
\end{eqnarray}
In the standard quantization, the coefficients in leading and subleading terms of (\ref{UVexp}) correspond to the external source and the expectation value of dual scalar operators $\Phi^I(t,x^i)$,  respectively. These two operators are nothing but the comoving spatial coordinates in the Lagrangian formulation of solids \cite{Endlich:2012pz,Nicolis:2013lma,Nicolis:2015sra}.
\begin{itemize}
    \item \textit{Explicit breaking.} When $A<5$, the UV expansion is controlled by the $u-$independent term: $\phi^I_{(0)}(t,x^i)=\delta^I x^i$. In this case, the translations are explicitly broken by introducing an external source that is dependent on the spatial coordinates. Then, the total momentum of the system becomes non-conserved. This momentum relaxation mechanism plays a crucial role in the transport properties, allowing the system to acquire finite DC (charge and thermal) conductivities \cite{Andrade:2013gsa}.

\item \textit{Spontaneous breaking.}  On the contrary, if $A>5$, the $u-$independent term $\phi^I_{(0)}(t,x^i)$ becomes subleading and the background configuration (\ref{axionbg}) should be interpreted as a non-trivial vacuum expectation value $\langle \Phi^I\rangle=\delta^Ix^i$, implying that the translational invariance of the state is now broken spontaneously and the boundary system is solid like. One can further confirm the spontaneous nature of the symmetry breaking via introducing the metric and axion perturbations and calculating the response function of the shear stress and the collective modes, which recover the elastic response and the phonon spectrum in solids \cite{Alberte:2017oqx}. Nevertheless, since no inhomogeneous lattice structure is incorporated into the setup, the holographic description can only capture the long-wavelength behavior of solids, rendering all microscopic details negligible.

\item\textit{Pseudo-spontaneous breaking.} Apart from the two cases discussed above, there is another type of symmetry breaking corresponding to the simultaneous presence of the two different breaking mechanisms. This regime requires weak explicit breaking, such that the spontaneously broken symmetry is approximate. Then, the would-be gapless phonons acquire a small mass and become pseudo-Goldstone modes. The holographic realization of pinned phonons was considered within the axion model as well as some more complicated holographic setups \cite{Alberte:2017cch,Andrade:2017cnc,Amoretti:2018tzw}. In the presence of a net charge, the slightly gapped mode can be viewed as an analogy to the sliding mode of charge density waves (CDWs) that is pinned due to the impurities or disorders. Meanwhile, the interplay of SSB and ESB also induces a universal relaxation for the phason of CDWs that controls the DC conductivity. Such a  dissipative effect was revealed first in the holographic Q-lattice model \cite{Amoretti:2018tzw,Amoretti:2019cef} and was later verified in various other holographic systems and non-holographic theories with broken approximate symmetries in the past few years \cite{Baggioli:2020haa,Delacretaz:2021qqu,Armas:2023tyx}. And, in a  more recent work by one of the authors and his collaborators, it is shown that the critical fluctuations can modify the universal relation in a non-analytic manner \cite{Tan:2024fuq}. 
\end{itemize}

In most of the cases that follow, we will focus only on the second case above, i.e., the purely spontaneous symmetry breaking (SSB) pattern beyond the linear elastic regime. In addition, we take the power-law forms of the potential function, $W(X,Z)=X^MZ^N$, as the benchmark model for simplicity. In $(3+1)$-dimensional bulk theory, the condition of SSB becomes $A=2M+4N>5$.
\section{Loading a finite shear on holographic solids}\label{sec:finite shear}
\subsection{Holographic setup for finite shear strain}
In order to introduce a finite shear deformation, we need to break the SO(2) symmetry on the $x-y$ plane further. Following the idea from the non-dissipative effective field theory, one can take a new scalar profile as follows \cite{Alberte:2018doe}:
\begin{eqnarray}\label{pureshear}
\bar{\phi}^I=\langle\Phi^I\rangle=M_i^I\,x^i\quad\text{with}\quad M_i^I = \begin{pmatrix} \sqrt{1 + \epsilon^2/4} & \epsilon/2 \\ \epsilon/2 & \sqrt{1 + \epsilon^2/4} \end{pmatrix}.
\end{eqnarray}
Rotating to the diagonal basis, one can find that the two axions of different magnitudes indeed break the rotational symmetry. Here, $\epsilon$ is a dimensionless parameter that characterizes the strength of anisotropy. Then, the background ansatz should take the following form:
\begin{eqnarray}
    ds^2=\frac{1}{u^2}\left[-f(u)e^{-\chi(u)}dt^2+\frac{1}{f(u)}du^2+\gamma_{ij}(u)dx^{i}dx^j\right],\quad {\Lambda\equiv-3},\label{metic}
\end{eqnarray}
where $f(u)$, $\chi(u)$ and $\gamma_{ij}(u)$ can be solved numerically.  To facilitate the calculation, we re-parametrize $\gamma_{ij}(u)$ and $M^{I}_{i}$ as follows,
\begin{eqnarray}
M^{I}_{i}=\begin{pmatrix}
    \cosh(\Omega/2)  &  \sinh(\Omega/2) \\
     \sinh(\Omega/2) &   \cosh(\Omega/2)
\end{pmatrix},\quad
    \gamma_{ij}(u)=\begin{pmatrix}
        \cosh[h(u)]  &  \sinh[h(u)] \\ 
        \sinh[h(u)]  &  \cosh[h(u)]
    \end{pmatrix}
\end{eqnarray}
with the constant $\Omega$ related to $\epsilon$ via $\epsilon=2\,\text{sinh}(\Omega/2)$. Inserting these into the Einstein equation, we obtain that 
\begin{eqnarray}
    0&=&2\chi'-uh'^2,    \label{EOM1}\\
0&=&f(u\chi'+6)-2\left[uf'+3-m^2W(\bar{X},\bar{Z})\right],  \label{EOM2}\\
    0&=&h''+h'\left(\frac{f'}{f}-\frac{2}{u}\right)-\frac{1}{4}uh'^3-\frac{2m^2W_h(\bar{X},\bar{Z})}{u^2f(u)},\label{EOM3}
\end{eqnarray}
where $W_h\equiv\partial{W}/\partial{h}$, $\bar{X}=u^2\cosh(\Omega-h(u))$ and $\bar{Z}=u^4$ represent the background values of $X$ and $Z$, respectively. These equations can be solved numerically by using the following boundary conditions:
At the horizon $u = u_h$:\quad $f(u_h) = 0$,\quad $h(u_h) = h_h$ (a constant).  Near the AdS boundary $u \rightarrow 0$:\quad $f(u)\rightarrow1$,\quad $h(u)\rightarrow0$.
Note that, near the boundary, $h(u)$ behaves as 
\begin{eqnarray}
h(u)\approx \mathcal{H}_{(0)}+\dots+\mathcal{H}_{(3)}u^3+\dots.\label{hUV}
\end{eqnarray}
According to the holographic dictionary \cite{deHaro:2000vlm}, the leading term $\mathcal{H}_{(0)}$ is related to the external source of the boundary shear stress $T_{xy}$ and $\mathcal{H}_{(3)}$ in the subleading term is related to its expectation value.\footnote{More precisely, the  identification $\sigma\equiv\langle T_{xy}\rangle=\frac{3}{2}\mathcal{H}_{(3)}$ holds when $\mathcal{H}_{(0)}=0$ \cite{Baggioli:2020qdg}. We will only consider this case throughout the paper.} Then, the boundary condition $h(u=0)= 0$ implies fixing $\mathcal{H}_{(0)}=0$ such that the gravity part does not contribute to the shear strain on the boundary. In consequence, the strain effect is solely encoded in (\ref{pureshear}). One can further check that the deformation matrix satisfies
\begin{eqnarray}
\text{det}[M_i^I]=1,
\end{eqnarray}
which preserves the volume element of the material metric. For small $\epsilon$, the spatial reference metric associated with the deformed configuration becomes 
\begin{eqnarray}
ds_{\text{str}}^2\approx dx^2+dy^2+2\epsilon\,dxdy+\mathcal{O}(\epsilon^2).
\end{eqnarray}
It matches precisely the way of infinitesimal shear strain appearing in the line element of solids in the linear elasticity theory \cite{Landau:1986aog}. Obviously, the physical meaning of the parameter $\epsilon$ is nothing but the magnitude of shear strain. Tuning the parameters $\epsilon$ (or equivalently, $\Omega$) to different values allows us to generate different magnitudes of shear loading on the boundary solids. Thermodynamic quantities in the boundary system, such as temperature and entropy density, can be extracted directly by computing their counterparts for the black hole.

\begin{figure}
    \centering
\includegraphics[width=0.52
    \linewidth]{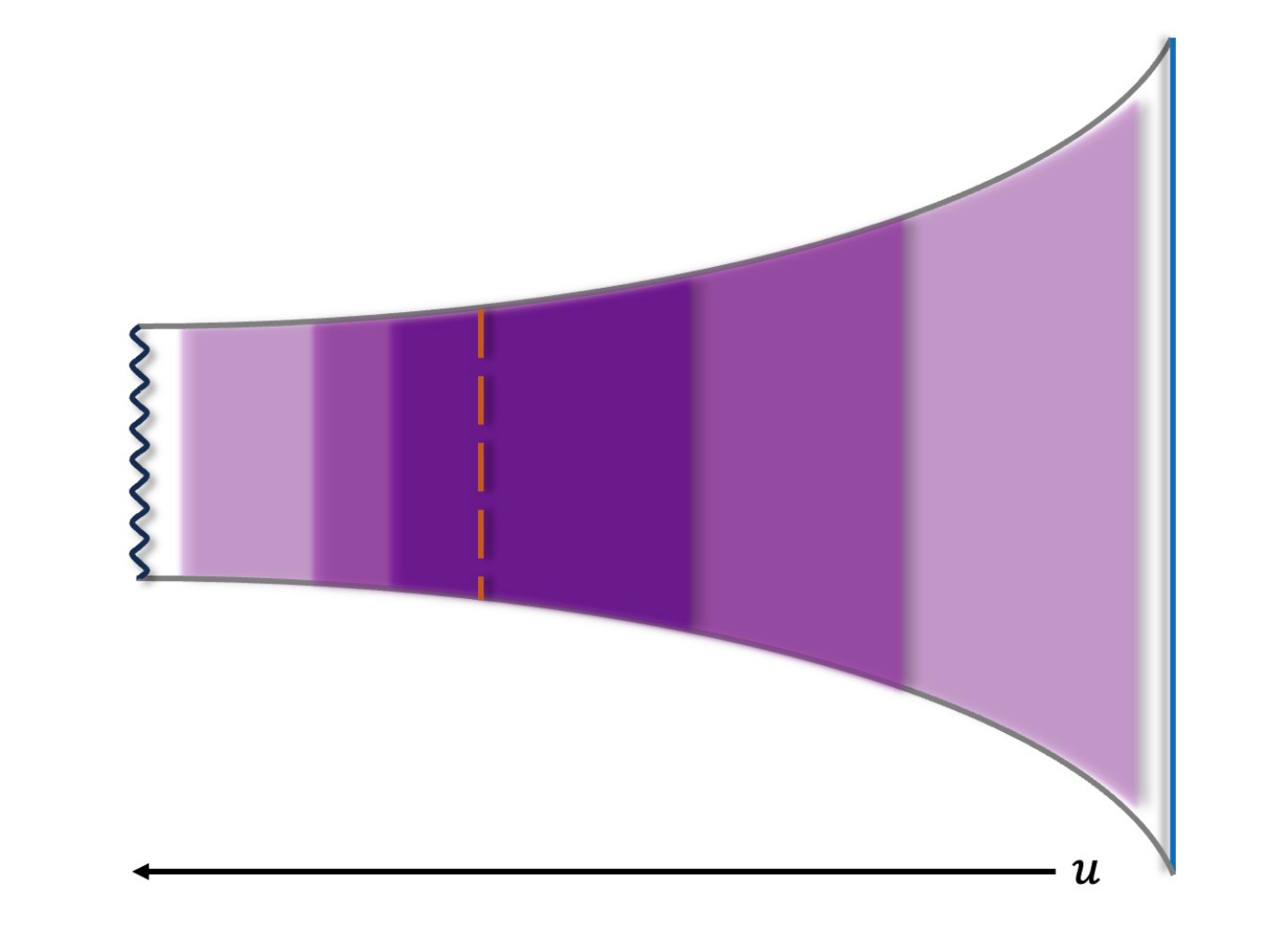}
    \caption{An illustration of the global black hole geometry for holographic solids under shear strain. It is found that the shear deformation makes inner horizons unstable, hence leading the black hole geometry to terminate at a spacelike singularity (denoted by the wave line). Here, $u$ denotes the radial coordinate that runs inward from the AdS boundary into the bulk. The dashed orange line represents the event horizon. The shaded regions correspond to the analytic domain-wall geometry (\ref{analyticgeo}) generated under various magnitudes of shear strain which expands as the strain increases and is confined by two emergent scales: $u_*$ outside the black hole and $u_K$ in the black hole interior. In the large shear limit, the domain-wall geometry expands infinitely and tends to dominate the bulk geometry.}\label{blackholegoe}
\end{figure} 

\subsection{Diving into black hole interiors}
The main motivation for studying the interior of a black hole stems from the profound challenges that it presents to our understanding of spacetime. These include the presence of singularities, where the prediction of general relativity breaks down, and the instability of Cauchy horizons \cite{Poisson:1989zz,Dafermos:2003wr}, which raises questions about the causal integrity of spacetime. Moreover, the oscillatory dynamics near space-like singularities, as described by the Belinski–Khalatnikov–Lifshitz (BKL) conjecture \cite{Lifshitz:1963ps,Belinsky:1970ew,Belinskii:1973sud}, and the insights provided by the holographic duality—mapping gravitational quantities to observables of quantum field theory, for instance, correlation functions, entanglement entropy as well as quantum complexity—offer a novel angle for exploring this otherwise inaccessible region for external observers \cite{Fidkowski:2003nf,Festuccia:2005pi,Hartman:2013qma,Stanford:2014jda,Brown:2015bva,Baiguera:2025dkc} (see section \ref{sec:complexity} for such an example).   Pioneering work on black hole interiors of holographic systems can be found in \cite{Hartnoll:2020fhc} where the boundary dual is a strongly-coupled superfluid. Here, we outline what changes take place inside the black hole when finite shear is loaded on holographic solids. Further details can be found in our recent published work \cite{Xu:2025edz}.
\begin{itemize}
    \item \textit{Instability of Cauchy horizons.} For a wide range of potential forms $W(X,Z)$, there can exist more than one horizon at zero strain.
It has been demonstrated both analytically and numerically that, as long as the potential satisfies $W(\bar{X},\bar{Z})\geq 0$, anisotropy generated by shear of any strength produces dynamical instability of the Cauchy/inner horizons inside the event horizon. This instability is  different from the appearance of inner horizon driven by charged scalar or vector hair \cite{Hartnoll:2020rwq,Hartnoll:2020fhc,Cai:2020wrp,Cai:2021obq}, for it arises purely from shear-induced anisotropy in space. As a result, the global spacetime contains only a single horizon, and the curvature singularity turns spacelike, aligning with the strong cosmic censorship (SCC) conjecture. Recently, this conclusion has been generalized to a wide class of anisotropic black holes within the Einstein gravity \cite{Peng:2026baq}.

\item \textit{Collapse of Einstein-Rosen bridge.} 
The elimination of the inner horizon under shear deformation triggers a
dynamical instability accompanied by the collapse of the Einstein--Rosen (ER)
bridge. For small shear, this collapse occurs within an extremely
narrow temporal range near the location of the would-be inner horizon $u=u_i$.\footnote{Note that the $u$-direction becomes temporal inside the horizon.} The key signatures are
an abrupt exponential suppression of the metric component $g_{tt}$ (which
quantifies the proper distance), and a sudden saturation of the spatial
anisotropy variable $h'(u)$ to a finite magnitude, where it would otherwise
diverge at the horizon. The collapse becomes more violent as the shear strain
decreases: smaller $\Omega$ leads to a more pronounced jump in $h'(u)$ and a
steeper decay of $g_{tt}$, with the crossover width scaling inversely with
$\Omega$. A semi-analytical treatment near $u_i$---where the potential term
becomes negligible---reproduces the rapid transition from linear to exponential
behavior in $g_{tt}$ and the logarithmic growth of $h(u)$. These features are
consistent across different potential forms, confirming that ER collapse
is a generic response to shear-induced instability of inner horizons.

\item \textit{Kasner epoch.} In the far interior region ($u\gg u_h$), regardless of shear strength or the form of potential,
the spacetime universally enters an anisotropic Kasner epoch,
characterized by power-law scaling of the metric components with three exponents
$p_t,\,p_x,\,p_y$ that obey the standard Kasner relations
$p_t+p_x+p_y=1$ and $p_t^2+p_x^2+p_y^2=1$. The exponents are determined by a
single parameter $\beta=uh'(u)/2$ that encodes the spatial anisotropy. For
power-law potentials $W=X^MZ^N$, a Kasner epoch is stable all the way to the singularity
only if $\beta^2-2M|\beta|+3-2M-4N>0$ is satisfied.  Otherwise, the growing contribution of the
axion potential results in a transition to a new later Kasner epoch from the earlier one. Depending on the
parameters $M$ and $N$, the system exhibits zero, one, or even more alternations
before settling into a stable Kasner universe whose exponents become, in the
large-shear limit, universal constants fixed by the potential. For the potential that contains 
exponential terms (e.g., $W=e^X-1$), no stable epoch can ever be reached, since
the potential diverges faster than any power law and drives an endless
succession of Kasner epochs with growing oscillation amplitude toward the
singularity, reminiscent of BKL billiard dynamics. Unlike in
the standard BKL scenario, where Kasner exponents are set by the preceding epoch,
the exponents here display sensitivity to shear strength and temperature,
highlighting the distinctive influence of shear-induced anisotropy on the dynamics of black hole
interior.

\item \textit{Emergence of intermediate domain-wall  geometry under large shear.} For power-law axion potentials $W(X,Z)=X^M Z^N$, sufficiently large shear deformations suppress
the ER collapse, and an intermediate domain-wall geometry emerges
instead:
\begin{align}
       & f(u)\simeq f_0\left[1-\left(\frac{u}{u_h}\right)^{3+\frac{9}{\nu^2}}\right],\quad f_0=\frac{1}{(1+\frac{3}{\nu M})(1+\frac{3}{\nu^2})}<1,\nonumber\\
 & h(u)\simeq\frac{6}{\nu}\log\left(\frac{u}{u_*}\right),\quad
    \chi(u)\simeq\frac{18}{\nu^2}\log\left(\frac{u}{u_h}\right)+\chi_h, \quad \nu\equiv\frac{3M}{M+2N},\label{analyticgeo}
\end{align}
where $\chi_h = \chi(u_h)$. This analytic solution spans from a scale $u_*$ near the UV boundary,
through the event horizon $u_h$, to a deep interior scale $u_K$, interpolating
between an anisotropic Lifshitz-like scaling geometry near the boundary and a
Kasner epoch in the interior.\footnote{Here, the power-law form $W=X^M Z^N$ is chosen only for simplicity. However, the emergence of the Lifshitz scaling geometry does not require $W$ to be the power-law form. It suffices that $W$ can be a general analytic function of $X$ and $Z$ that vanishes towards the boundary. Then, one can always expand $W$ in terms of the power-law functions of $X$ and $Z$ in the region that is sufficiently close to the boundary.
 } The early Kasner exponents behind the horizon are
fixed directly by the potential indices, $\beta=(M+2N)/M$. As the shear
increases ($\Omega\gg1$), the transition scale $u_K$ is pushed toward the
singularity and the domain-wall region expands. In the large-shear limit the
analytic solution dominates the bulk spacetime and governs the black hole dynamics. Note that the Lifshitz-like scaling geometry corresponds to a new fixed point on the boundary, and its impacts on the dual system will be addressed in the following sections.
\end{itemize}
\section{Nonlinear elastic response}\label{sec:nonlinear}
We now turn
to the nonlinear elastic response of the boundary system. According to the holographic dictionary, the coefficient
$\mathcal{H}_{(3)}$ in the UV expansion of $h(u)$ gives the shear
stress $\sigma\equiv\langle T_{xy}\rangle$. One can therefore obtain the
stress--strain curve by numerically solving the background equations and
extracting the coefficient $\mathcal{H}_{(3)}$ as a function of $\Omega$, the shear parameter. 

For small shear deformation, 
$\epsilon\simeq\Omega\ll 1$, the axion term in the holographic action acts as a small source for $h(u)$. In this case, one can obtain the stress in the linear elastic regime by solving Eq.~(\ref{EOM3}) perturbatively,
\begin{equation}
\sigma(\epsilon)=G\,\epsilon+\mathcal{O}(\epsilon^3)
\end{equation}
with
\begin{equation}
G = m^2 \int_{0}^{u_h} \frac{W_X(\zeta^2,\, \zeta^4)}{\zeta^2}\, d\zeta, 
 \label{eq:sigma-linear}
\end{equation}
the static shear modulus at zero strain \cite{Alberte:2016xja}.

Beyond linear response, the stress becomes a more complicated function of the strain which depends on the choice of the potential function $W(X,Z)$. For the benchmark potential
$W(X,Z)=X^{M}Z^{N}$, the stress-strain curves display two distinct scaling
regimes \cite{Baggioli:2020qdg},
\begin{equation}
 \sigma(\epsilon)\sim \epsilon^{\,\nu_{1}}\ \text{(medium strain)},
 \qquad
 \sigma(\epsilon)\sim \epsilon^{\,\nu_2}\ \text{(asymptotically large strain)},
 \label{eq:two-regimes}
\end{equation}
with $\nu_{1}=2M$ 
and $\nu_2=\nu$ defined in (\ref{analyticgeo}). Note that the first one only emerges at high temperatures, whereas  the latter one appears as long as the strain is sufficiently large. Furthermore, both exponents can lie above or below unity (strain stiffening or softening).

The two regimes have distinct physical origins: At medium strain
($\epsilon\gtrsim1$) and high temperatures ($m/T\ll1$), the spin-2 profile is induced
at $O(m^{2})$ and Eq.~(\ref{EOM3}) can be again solved perturbatively upon the deformed
black-brane background by integrating $W_X$ from the horizon to the UV
boundary \cite{Baggioli:2020qdg}:
\begin{align}
 \sigma &\simeq m^2 \sinh(\Omega)\int_{0}^{u_h} \frac{W_X\left(\zeta^2\cosh(\Omega), \zeta^4\right)}{\zeta^2} d\zeta\\ \nonumber
&=
 \frac{M}{2(2M+4N-3)}\,m^{2}u_{h}^{\,2M+4N-3}\,
\epsilon\sqrt{4+\epsilon^{2}}\,(2+\epsilon^{2})^{M-1},
 \label{eq:sigma-pert}
\end{align}
whose large-strain limit scales as $\epsilon^{2M}$, fixing $\nu_{1}=2M$. Since
$u_h$ enters independently of the strain, this first regime is intrinsically thermal and is fully
developed only in isothermal curves at sufficiently high $T/m$ and disappears
as $T\to0$. The latter scaling is entirely beyond the perturbative regime and can be explained by the analytic geometry (\ref{analyticgeo}), which features an anisotropic Lifshitz-like scaling close to the UV boundary associated with the scale
\begin{equation}
 u_{*}\simeq u_{h}\,
 \exp\!\left[-\frac{M}{2(M+2N)}\,\Omega\right].
 \label{eq:ustar}
\end{equation}
As mentioned in the previous section, this geometry is associated with an emergent fixed point, which is not limited to power-law potentials but applies to very general potentials for arbitrary temperature.
Since the UV expansion~(\ref{hUV}) implies $\mathcal{H}_{(3)}\sim u_{*}^{-3}$, one finds
\begin{equation}
 \sigma\sim u_{*}^{-3}
 \sim \exp\!\left[\frac{3M}{2(M+2N)}\,\Omega\right]
 \sim \epsilon^{\,\nu},
 \label{eq:sigma-nu2}
\end{equation}
where $\epsilon=2\sinh(\Omega/2)\simeq e^{\Omega/2}$ was used. This second regime
survives down to $T=0$ and is
controlled by the new fixed point emerged in the large shear regime. 
\section{Entropy}\label{sec:entropy}

In holographic systems, the Bekenstein-Hawking entropy is directly mapped to the entropy of the boundary system. This provides a more efficient  way to study the thermodynamic properties, especially for complex systems where conventional statistical methods are difficult to apply. 

Near the black hole horizon \(u = u_h\),  the background equation (\ref{EOM2}) reduces to
\begin{equation}
3 - m^2 W\left(u_h^2 \cosh\left(\Omega - h_h\right), u_h^4\right) = -u_h f'(u_h),\label{eomh}
\end{equation}
where $h_h \equiv h(u_h)$. In the large shear limit, $\Omega \gg 1$, the left-hand side of the equation becomes approximately constant, so the scaling behavior of the entropy density is fully controlled by the asymptotic structure of the axion potential. For the power-law potential \(W(X,Z) = X^M Z^N\), the shear mode $h(u)$ and the factor $\chi(u)$ take logarithmic forms in (\ref{analyticgeo}) at $u \gtrsim u_*$. Noticing that $\cosh(\Omega-h_h) \approx \frac{1}{2}e^{\Omega-h_h}$ and $\Omega-h(u_*)\approx \Omega$, one can evaluate the horizon value of the potential as follows,
\begin{align}
W\big|_{u=u_h} \approx 2^{-M} u_h^{2(M+2N)} e^{M(\Omega - h_h)}
= 2^{-M} u_h^{2(M+2N)} \left(\frac{u_*}{u_h}\right)^{2(M+2N)}
\sim u_*^{2(M+2N)}.
\end{align}
On the other hand, for a fixed temperature ($T=\text{const.}$), we have that
\begin{align}   
f'(u_h) \sim e^{\chi_h/2}\sim u_h^{\frac{(M+2N)^2}{M^2}} u_*^{-\frac{(M+2N)^2}{M^2}}.
\end{align}
Matching scalings of the two sides of Eq.~(\ref{eomh}) gives rise to $u_h \sim u_*^{\frac{(M+2N)^2}{M^2 + (M+2N)^2}}$. Then, the entropy density can be obtained as follows
\begin{align}
s=\frac{4\pi}{u_h^2} \sim \epsilon^{\frac{2M(M+2N)}{M^2 + (M+2N)^2}}
=\epsilon^{\frac{6\nu}{9+\nu^2}}.
\end{align}
Finally, we obtain a stress-strain relation:\footnote{The entropy-stress scaling was first obtained numerically in \cite{Pan:2021cux}, where the accompanying analytic derivation discarded the right-hand side term of (\ref{eomh}) and failed to get the correct exponent. We derive the correct scaling here successfully by using the analytic geometry (\ref{analyticgeo}) and considering the full equation (\ref{eomh}).}
\begin{equation}
s \sim \sigma^\xi, \quad \quad\xi^{-1} = \frac{3}{2}\left(1+\frac{\nu^2}{9}\right),
\end{equation}
which is in perfect agreement with the numeric result of \cite{Pan:2021cux} in the large shear regime. 

Since the exponent $\xi>0$, the system becomes more entropic with increasing shear, referring to the `rejuvenation effect', where shear lifts the system out of deep metastable states and increases the number of accessible configurations. This behavior is in stark contrast to that of ordered crystals, in which entropy always decreases under shear \cite{Jin_2021}, and also departs from the prediction of mean-field theories of glasses that entropy remains constant \cite{PhysRevLett.114.015701}. Notably, this scaling law and the fact that $\xi$ decreases monotonically with $\nu$ are cross-verified by both configurational entropy and Edwards entropy measurements in numeric simulations of jammed granular matter \cite{Berthier_2017,Pan:2021cux}. 
Together with the non-zero residual entropy at zero temperature (analogous to the configurational entropy of amorphous solids), these features point to the glassy nature of the dual boundary system.

\section{Complexity of formation}\label{sec:complexity}
Quantum complexity is originally a physical quantity in quantum information theory, which measures the difficulty of preparing a target state or implementing a unitary transformation with certain computational resources. Recently, owing to holography, this concept has also been closely linked to strongly gravitating systems such as black holes \cite{Baiguera:2025dkc}. Here, we introduce how shear deformations affect the quantum complexity of the dual boundary system. 

In the holographic framework, there exist several different proposals for computing complexity. For instance, Complexity = Volume (CV), Complexity = Action (CA), Complexity = Anything, etc. Nevertheless, calculations corresponding to these proposals are mainly based on two-sided eternal AdS black holes that are dual to thermofield double (TFD) states on boundary \cite{Maldacena:2001kr}:
\begin{align}\label{TFD}
|\text{TFD}\rangle=\frac{1}{Z}\sum_{n}e^{-\frac{E_n}{2T}}e^{-iE_n(t_\text{L}+t_\text{R})}|n\rangle_\text{L}\otimes|n\rangle_\text{R},
\end{align}
where $t_{\text{L},\text{R}}$ are boundary times, $T$ is the temperature, $E_n$ and $|n\rangle$ are the eigenenergy and the associated eigenstates, $Z$ is the partition function, $\text{L}$ and $\text{R}$ label two non-interacting entangled subsystems. The first CV conjecture claims that complexity is equal to the volume of the maximal constant-time slice anchored at symmetric boundary times ($t_{\text{L}}=t_{\text{R}}$) \cite{Susskind:2014rva,Stanford:2014jda},
\begin{eqnarray}
\mathcal{C}=\text{max}\left[16\pi \mathcal{V}(\mathcal{B}) \right].
\end{eqnarray}
Here, we have adopted conventions $16\pi G_N\equiv 1$ and $L\equiv1$. Such a holographic proposal on quantum complexity is now referred to as CV1.0. Subsequently, other prescriptions such as CV2.0 and CA have been put forward, which are associated with the volume and the action of the Wheeler–DeWitt (WdW) patch, respectively. More recently, the `Complexity = Anything' proposal has also been introduced, which relaxes the constraint on specific bulk geometric observables and admits a broader class of holographic candidates for complexity. Readers may refer to \cite{Brown:2015bva,Brown:2015lvg,Couch:2016exn,Belin:2021bga,Belin:2022xmt} for further details on these developments.

In the following, we focus on the complexity of formation that is the additional complexity arising in preparing sheared states compared to preparing the unstrained state.\footnote{The main difference between this definition of complexity of formation and the original one  proposed in \cite{Chapman:2016hwi} is that the reference state is no longer chosen as two copies of the AdS vacuum here. We regard this definition as more physically intuitive. Nevertheless, the final result is independent of the choice of the definition.} In the CV1.0, it is given by
\begin{eqnarray}   \Delta\mathcal{C}=16\pi \Delta \mathcal{V}=16\pi \left[\mathcal{V}(\epsilon\neq0)-\mathcal{V}(\epsilon=0)\right],
\end{eqnarray}
This quantity was first introduced in \cite{Chapman:2016hwi} using
the CV1.0 and CA proposals. It was found that, the complexity of formation grows linearly with the thermal entropy of the system in the high temperature regime:
\begin{eqnarray}   
\Delta\mathcal{C}=k_d\,S, \label{CScorrelation}
\end{eqnarray}
where $k_d$ depends on the number of spatial dimensions of the boundary system---$d$. However, it is recently demonstrated that the complexity-entropy correlation no longer holds for rotating black holes and the complexity should be associated with the thermodynamic volume in such cases \cite{AlBalushi:2020rqe,AlBalushi:2020heq}.

In our holographic model, the volume difference simplifies to
\begin{eqnarray}
\Delta\mathcal{V}&=&\mathcal{V}(\epsilon\neq0)-\mathcal{V}(\epsilon=0),\nonumber\\
&=&2V_{(2)}\left[\int^{u_h}_{0}\frac{du}{u^3\sqrt{f(u)}}-\int^{u_h}_{0}\frac{du}{u^3\sqrt{f(u,\epsilon=0)}}\right],\nonumber\\
\label{2dinte}
\end{eqnarray}
where $V_{(2)}=\iint dxdy$ is the spatial area of the boundary system and the blackening factor of the unsheared black hole can be expressed analytically,
\begin{eqnarray}
    f(u,\epsilon=0)=1-\left(\frac{u}{u_h}\right)^3+\frac{m^2(u^\eta-u^\eta_h)u^3}{\eta},
\label{noshear}
\end{eqnarray}
where the constant $\eta\equiv 2M+4N-3$. In the large shear limit, we can apply the background geometry with the analytic solution (\ref{analyticgeo}). It is easy to find that the complexity of formation depends on the emergent scale $u_*$ in the way that $\Delta\mathcal{C}\sim u_*^{-2}$. Recalling that $\sigma \sim u_*^{-3}$, we derive a rather universal scaling relation $\Delta\mathcal{C} \sim \sigma^{2/3}$ that is independent of the parameters $M$ and $N$.
Obviously, the origin of such a universal scaling is the result of the emergence of the new fixed point in the large shear limit. 
Since the domain-wall geometry (including the interior of the black hole) dominates the entire bulk in the large shear limit, one can also analytically prove that it is valid for other proposals of holographic complexity that involve black hole interiors \cite{Xu:2025uzo}.

The universal scaling above can be generalized into general dimensions. For the $d+1$-dimensional boundary system, it is found that the domain-wall geometry can always appear in the large shear regime.\footnote{For more details, one can refer to the appendix of \cite{Xu:2025uzo}.}
In this case, we have that $\Delta\mathcal{C}\sim u_*^{-(d-1)}$ and $\sigma \sim u_*^{-d}$ which lead to 
\begin{eqnarray}\label{scalingintro}
\Delta\mathcal{C}\sim \sigma^{d/(d+1)}.\label{generalscaling}
\end{eqnarray}
Since the emergence of the Lifshitz-like fixed point just slightly depends on the form of the potential\footnote{Unlike the thermal entropy, power-law forms of potential are not necessary to derive the scaling (\ref{generalscaling}).}, the universal complexity-stress connection should be applied to a wide class of holographic systems. It would be interesting to test whether such a regime occurs in real materials.

Finally, comparing the Bekenstein-Hawking entropy, it is found that $\Delta\mathcal{C}$ and $s$ are  controlled by two different scales, $u_*$ and $u_h$. Consequently, the complexity-entropy correlation (\ref{CScorrelation}) can also be violated for sufficiently large shear no matter how high the temperature is.

\section{Mechanical failure}\label{sec:failure}
So far, we have not addressed the problem of the strength of solids, which is a hot topic in solid mechanics as well as material science. Mechanical failure/yielding describes the irreversible loss of load-bearing capacity and structural integrity in a solid under stress beyond its intrinsic strength. For real materials, stress-strain curves will not extend into the infinitely large deformation regime. Instead, they typically terminate at certain breaking points. 

Nevertheless, we still lack a unified theoretical understanding of mechanical failure so far, except for some phenomenological or semi-empirical methods. Recent studies based on DFT and EFT have attempted to obtain a relatively physical description of mechanical failure in terms of phonon instability \cite{PhysRevLett.91.135501,Esposito:2026diu}. However, these descriptions ignore dissipative effects at finite-temperatures, and can thus only work for the ideal non-dissipative scenario at zero-temperature. Since holography encodes the dissipative effects through the dynamics of black hole horizons, the holographic solid models will help us to gain a more complete understanding of the elasticity bounds in a finite temperature system. Following some non-holographic studies, we shall determine the critical deformation the system can sustain by diagnosing the linearized stability upon the sheared backgrounds. 

Consider the $3+1$-dimensional holographic model. Since the shear strain breaks the rotational symmetry in the $x-y$ plane, all the  modes of fluctuating fields are coupled and their 
dispersion relations become angle-dependent. We take the general form
\begin{align}\label{ansiolinear}
\delta \chi_A\sim \text{exp} \left(-\,i\,\omega\,t\,+\,i\,k\,x\,\text{cos}\,\theta\,+\,i\,k\,y\,\text{sin}\,\theta\,\right),
\end{align}
for the fluctuating fields, $\delta \chi_A\equiv \{\delta g_{tt},\,\delta g_{xx},\,\delta g_{yy},\,\delta g_{tu},\,\delta g_{uu},\,\delta \phi^{x},\delta g_{ty},\,\delta g_{xy},\,\delta g_{uy},\,\delta \phi^{y}\}$. where $k\equiv|\Vec{k}|$ is the wave number, and $\theta$ denotes the angle between the wave vector $\Vec{k}$ and the $x$-axis. The equations of motion governing perturbations are derived by substituting Eq. \eqref{ansiolinear} into the Einstein equation and scalar field equations. To compute the dispersion relations of the collective modes on boundary, we need to calculate the quasi-normal modes (QNMs) by imposing the infalling condition at the horizon and the sourceless condition at the AdS boundary.

The numeric result reveals that dispersion relations of collective modes are qualitatively unaffected under finite shear. Specifically, in the hydrodynamic regime (with small $\omega$ and $k$), we confirm the existence of two pairs of sound modes (acoustic phonons) and one diffusive mode with the dispersion relations given by:
\begin{align}
    & \text{sound modes:}\quad\; \bold{\omega}\,=\,\pm\,v_{1,2}(\theta,\epsilon)\,k\,-\,\frac{i}{2}\,\Gamma_{1,2}(\theta,\epsilon)\,k^2\,,\label{smode}\\
    &\text{diffusive mode:}\;\;\bold{\omega}\,=\,-\,i\,D_\bold{\phi}(\theta,\epsilon)\,k^2\,.\label{dmode}
\end{align}
To distinguish the two sound modes, the subscript `1' denotes the sound mode with higher speed and `2' the one with lower speed. By our convention, in the limit of zero strain, mode `1' reduces to the longitudinal sound and mode `2' to the transverse sound, and the purely dissipative mode is nothing but the `crystal diffusion' \cite{PhysRevA.6.2401,Delacretaz:2017zxd}. In the following, we will show the main numeric results for various forms of the potential $W(X,Z)$. For more details, one may refer to \cite{Baggioli:2023dfj}.

\begin{itemize}
\item\textit{Systems evading mechanical failure:}

We first consider homogeneous solids with simple monomial potentials, such as $W(X) = X^M$ with $M > 5/2$. For small shear strain, the sound mode `1' and the diffusive
mode remain almost unaffected, while the sound mode `2' displays 
a strong softening at an intermediate wave-number. 
In addition, a strong interaction between the sound mode `2' and
the diffusive mode is observed in the region below the softening. Such an interaction
between these two modes becomes very complex and gives rise to a propagation gap in the
real part of the sound mode `2' when the system is beyond a critical strain. For very large strain, the propagation gap
closes, and we see that the dispersion relations greatly simplify and return to a shape similar to the case with zero strain.  

Through the stability analysis on QNMs, we confirm that this simple
holographic model is stable upon linear perturbations and exhibits remarkable resilience to mechanical failure even under large finite shear strain.

\item\textit{Systems exhibiting mechanical failure:}

If considering models with more complicated potentials that depend explicitly on $Z$ (e.g., $W= X^2Z^{1/2}$), it is found that the systems display a rich landscape of mechanical instabilities under sufficiently large shear strain, categorized into two distinct types: phonon instability and diffusive instability, both of which appear in the hydrodynamic regime. More precisely, the first instability corresponds to a complex sound speed with $v_2^2<0$, hence is also referred to as the gradient instability, while the second manifests through a negative diffusion constant $D_\phi<0$. These two kinds of instabilities appear along certain directions as increasing shear strain and are strongly influenced by temperature.
For various holographic models of this class, we find that the instability of the sound mode `2' always happens after the diffusive one, in contrast to the failure criterion derived within the DFT and EFT approaches \cite{PhysRevLett.91.135501,PhysRevB.89.184111,Alberte:2018doe,Pan:2021cux}. This yields a `phase diagram' drawing on an analogy to the stability of superfluids under background superflow \cite{Gouteraux:2022qix,Arean:2023nnn}, which suggests potential thermodynamic origins for the dynamical instability caused by the crystal diffusion. We can accordingly take the value of the shear strain at which the diffusion constant starts to vanish along some direction to be the criterion marking the onset of the system’s mechanical failure and define the elastic limit. 

Furthermore, by comparing the strain magnitudes at which the diffusion constant and sound speed vanish, we find that their difference exhibits the scaling behavior $\Delta\epsilon_0 = \epsilon_0^{(s)} - \epsilon_0^{(d)} \propto T^{3/2}$ at low temperatures. This implies that the two instabilities fully merge as $T\rightarrow 0$, bringing the holographic result into agreement with the predictions of the non-dissipative theories. 
\end{itemize}
In conclusion, the holographic description captures the real‑time dynamics of dissipative solid systems via black‑hole physics, yielding results that are beyond the scope of conventional non‑dissipative methods. This helps us to gain a more complete picture of the failure mechanism.

\section{Summary and discussion}\label{sec:summary}  

In this paper, we review recent progress in understanding solid state systems through a class of specific effective holographic models called axion models.
We focus on key findings in these systems under finite shear deformation, spanning global structure of black hole backgrounds, nonlinear elastic response, thermal entropy scaling, quantum complexity of formation and two distinct dynamical instabilities that may be associated with the mechanism of mechanical failure.
These advances build a unified description that provides a more complete picture of dissipative solid mechanics beyond conventional approaches. Apart from these, generalizing the holographic model applied in this paper by adding an extra U(1) gauge field and explicit breaking of translations, the effects of shear deformations on thermoelectric transport properties have been investigated in \cite{Ji:2022ovs}. In addition, with a charged complex scalar field further introduced, the holographic study is also extended to supersolid phases, and the shear-induced supersolid-to-normal phase transition is investigated \cite{Baggioli:2022aft}.

Nevertheless, several open questions still remain. For instance, it is unclear whether the dynamics of black hole interiors under shear give rise to novel universal behaviors \cite{Hartnoll:2026vhu}, whether the emergent fixed point induced by large shear has a realistic counterpart and how it modifies the incoherent transport and quantum chaos in solids \cite{Donos:2018kkm,Shenker:2013pqa}, whether the universal scaling relations uncovered in the large-shear limit can be tested by non-holographic methods, the connection between the diffusion instability and thermodynamics, and what impact other types of collective excitations, such as fractons \cite{Jain:2024ngx,Xia:2025ewv}, would have on the dynamical stability of the system.
We leave these to future work.

\begin{acknowledgments}
We would like to thank Matteo Baggioli, Li Li and Hao-Tian Sun for fruitful collaborations and  discussions on related topics. We also thank Ling-Zheng Xia for his kind help in figure plotting. This work is supported by the National Natural Science Foundation of China (NSFC) under Grants No.1267051015, 12605089 and 12275038. 
\end{acknowledgments}

\bibliographystyle{apsrev4-2}
\bibliography{References}
\end{document}